\documentclass[a4paper,USenglish,cleveref,autoref]{lipics-v2021} 
\hideLIPIcs
\title{Computing Tree-Interval-Membership Width}
\titlerunning{Computing Tree-Interval-Membership Width}
\author{Michelle D\"oring}{Hasso Plattner Institute, University of Potsdam, Germany}{michelle.doering@hpi.de}{0000-0001-7737-3903}{}
\author{Laura Larios-Jones}{School of Computing Science, University of Glasgow, United Kingdom}{Laura.Larios-Jones@glasgow.ac.uk}{0000-0003-3322-0176}{}
\authorrunning{M. D\"oring and L. Larios-Jones}
\Copyright{Michelle D\"oring and Laura Larios-Jones}
\ccsdesc[500]{Theory of computation~Parameterized complexity and exact algorithms}
\ccsdesc[500]{Mathematics of computing~Graph algorithms}
\keywords{temporal graphs, tree-interval-membership width, parameterized complexity, approximation algorithms}
\EventLongTitle{6th Symposium on Algorithmic Foundations of Dynamic Networks (SAND 2027)}
\EventShortTitle{SAND 2027}
\EventAcronym{SAND}
\EventYear{2027}

\usepackage[dvipsnames]{xcolor}
\usepackage{xspace}
\usepackage{fancyhdr}
\usepackage{needspace} 
\usepackage{tcolorbox}
    
\usepackage{graphicx}
\usepackage{tikz} 

\usepackage{amssymb}
\usepackage{amsthm}

\usepackage{amsmath,mathtools}
\usepackage{bbm}

\usepackage{stmaryrd} 
\usepackage{stackengine}
\usepackage[english,ruled,vlined,algo2e,linesnumbered]{algorithm2e}
\usepackage{bm}

\usepackage{multirow}
\usepackage{tabularray}
\usepackage{colortbl}

\usepackage{anyfontsize}
\usepackage[percent]{overpic}

\usepackage{dsfont}

\usepackage{algorithm}
\usepackage{algpseudocodex}

\usepackage{caption}
\usepackage{subcaption}

\crefname{result}{result}{results}
\Crefname{result}{Result}{Results}
\crefname{observation}{observation}{observations}
\Crefname{observation}{Observation}{Observations}

\definecolor{darkgray}{gray}{0.25}
    \newenvironment{construction*}{%
        \par\vspace{0.25\baselineskip}
        \pushQED{\qed}%
        \noindent\textcolor{darkgray}{$\triangleright$}\;%
        \noindent\textbf{\textcolor{darkgray}{Construction~\theconstruction.}}\ %
    }{%
      \popQED\par\vspace{0.25\baselineskip}
    }
\definecolor{MAGENTA}{cmyk}{0,1,0,0}
\theoremstyle{remark}

\newcommand{\gcal}{\ensuremath{\mathcal{G}}\xspace}

\newcommand{\lifetime}{\ensuremath{\Lambda}\xspace}

\newcommand{\NP}{\ensuremath{\mathtt{NP}}\xspace}

\newcommand{\Wone}{\ensuremath{\mathtt{W}[1]}\xspace}

\newcommand{\Wtee}{\ensuremath{\mathtt{W}[$t$]}\xspace}

\newcommand{\FPT}{\ensuremath{\mathtt{FPT}}\xspace}
\newcommand{\XP}{\ensuremath{\mathtt{XP}}\xspace}

    \newcommand{\tw}{\ensuremath{\mathsf{tw}}\xspace}

    \newcommand{\dtw}{\ensuremath{\mathsf{dtw}}\xspace}
    
    \newcommand{\tim}{\ensuremath{\mathsf{tim}}\xspace}

\usepackage{tabularx}
\newcommand{\problemtitle}[1]{\gdef\@problemtitle{#1}}
\newcommand{\probleminput}[1]{\gdef\@probleminput{#1}}
\newcommand{\problemquestion}[1]{\gdef\@problemquestion{#1}}

\usepackage{todonotes}

\newenvironment{tightcenter}
 {\parskip=0pt\par\nopagebreak\centering}
 {\par\noindent\ignorespacesafterend}

\usepackage{tikz}
\usetikzlibrary{calc}
\usepackage{xargs}
\usepackage{xifthen}
\usepackage{framed}

\usepackage{ctable}

\newlength{\RoundedBoxWidth}
\newsavebox{\GrayRoundedBox}
\newenvironment{GrayBox}[1]%
   {\setlength{\RoundedBoxWidth}{\textwidth-10.5ex}
    \def\boxheading{#1}
    \begin{lrbox}{\GrayRoundedBox}
       \begin{minipage}{\RoundedBoxWidth}%
   }{%
       \end{minipage}
    \end{lrbox}%
    \begin{tightcenter}%
    \begin{tikzpicture}%
       \node(Text)[draw=black!90,fill=white,rounded corners,%
             inner sep=2ex,text width=\RoundedBoxWidth]%
             {\usebox{\GrayRoundedBox}};
        \coordinate(x) at (current bounding box.north west);
        \node [draw=white,rectangle,inner sep=3pt,anchor=north west,fill=white] 
        at ($(x)+(6pt,.75em)$) {\boxheading};
    \end{tikzpicture}
    \end{tightcenter}\vspace{0pt}%
    \ignorespacesafterend
}

\DeclareMathOperator{\ov}{\mathsf{ov}}

\newif\iflong
\newif\ifshort
\longtrue

\iflong
\else
\shorttrue
\fi

\nolinenumbers

\begin{document}
\maketitle
\begin{abstract}
    Tree-interval-membership (TIM) width captures the temporal structure of a graph through a decomposition into time-labelled bags forming a tree. We study the complexity of finding such decompositions.
    
    We formulate TIM width as a weighted tree-partition problem on the component overlap graph, with each part confined to one time layer. Using this interpretation, we give an exact \XP algorithm that decides whether the TIM width is at most $k$ in $(n+M)^{\mathcal O(k)}$ time, where $n$ counts vertices and $M$ counts temporal edges.

    A correspondence with domino treewidth gives W[$t$]-hardness for every fixed $t\geq1$, parameterised by the target width $k$. 
    The same domino treewidth construction also rules out an \FPT approximation scheme unless $\FPT=\Wone$.
    Additionally, using a recent approximation hardness of treewidth on bipartite graph, we show that there is no polynomial-time constant-factor approximation unless $\mathsf{P}=\mathsf{NP}$.
    These three hardness results hold even for temporal graphs with only two snapshots.
    On the positive side, there does exist an \FPT time $\mathcal O(k^5)$-factor approximation algorithm for temporal graphs with two snapshots using the correspondence to domino treewidth.
\end{abstract}
\section{Introduction}
    A temporal graph $\gcal$ consists of a static graph and a labelling function 
    prescribing the times at which each edge is active. This impermanence of temporal edges makes temporal graphs much more expressive than their static counterparts. 
    %
    This added expressiveness often makes computational problems on temporal graphs harder than their analogues on static graphs, such as 
    exploration~\cite{akrida_temporalexplorer_2021}, 
    computing connected components~\cite{bhadra_complexityconnected_2003,deligkas_parameterizedcomplexity_2025}, separators~\cite{berman_vulnerabilityscheduled_1996,zschoche_complexityfinding_2020} or spanning trees~\cite{axiotis_sizeapproximability_2016,casteigts_minimumtemporal_2026}. Parameterised complexity offers a way to address this difficulty by seeking efficient algorithms when a suitable structural parameter is small. As of now, relatively few temporal graph parameters capture both the structure of the static footprint and how edges change over time. Tree-interval-membership (TIM) width is one such parameter.

    Enright, Hand, Larios-Jones, and Meeks~\cite{enright2026tim} define this parameter through a \textit{TIM decomposition}.
    Its bags partition the vertices at each time, contain whole snapshot components, and form a tree through their intersections at consecutive times. The width of a TIM decomposition is the size of its largest bag, and the \textit{TIM width} $\tim(\gcal)$ of a temporal graph \gcal is the minimum width over all TIM decompositions of \gcal.
    As such, the TIM width of a temporal graph upper bounds the treewidth of its static underlying graph.
    The TIM width parameter generalises vertex-interval-membership (VIM) width~\cite{bumpus_edgeexploration_2023} and three directional generalisations of VIM width~\cite{christodoulou_makinginterval_2024}, which require the decomposition to be a path and a rooted tree where the root is the unique bag at some time, respectively.
    TIM width admits \FPT algorithms for broad families of temporal problems. In the work introducing the parameter, Enright et al.~\cite{enright2026tim} give a meta-algorithm which characterises the problems for which \FPT algorithms with respect to TIM width exist. Even more recently, Döring, Enright, Larios-Jones, and Skretas~\cite{doring_fomso_2026} establish an MSO model checking meta-theorem for temporal graphs of bounded TIM width. They show that many temporal problems expressible in monadic second-order logic are in \FPT with respect to the TIM width of the input graph.
    Both meta-algorithms require a TIM decomposition as part of the input. The complexity of computing such a decomposition was stated as an open question by \cite{enright2026tim}; here we resolve it.

    \iflong  \paragraph*{Our contributions.}\fi
    We characterise TIM decompositions using the \textit{component overlap graph} $K$. Its nodes represent the connected components in the snapshots of the temporal graph, weighted by their size, and edges record intersections between components at consecutive times. A TIM decomposition corresponds exactly to a partition of the nodes of $K$ into single-time parts forming a tree. 
    Using this characterisation, we provide an exact \XP algorithm via a dynamic program. 
    For a target width $k$, we enumerate all \textit{admissible parts} for a partition of $K$: nonempty subsets of nodes of the same time layer whose total weight is at most $k$. Every bag of a TIM decomposition of width at most $k$ must correspond to one such admissible part.
    The dynamic program fixes a candidate parent part $B$ and recursively checks whether each component of $K-B$ can be partitioned into admissible parts that form a tree attached to \(B\) by a single edge.
    By first compressing long intervals of empty snapshots in the input graph, we bound the size of the overlap graph, and achieve a running time of $(n+M)^{\mathcal O(k)}$.

    To show hardness, we relate TIM width on two-snapshot temporal graphs to domino treewidth, where every vertex appears in at most two bags. For each vertex $v$ of a static graph~$H$, we create one component in snapshot 1 and 2. These components overlap so that the TIM bags containing the two copies of $v$ must be adjacent. For every edge $uv$ of $H$, additional overlaps between their components would form a cycle in the TIM decomposition tree unless the components representing $u$ and $v$ are in the same TIM bag in at least one snapshot. 
    As a result, the TIM bags correspond to domino bags that cover every edge of $H$ and let each vertex appear in exactly two bags.
    This gives \NP-hardness and W[$t$]-hardness for every fixed $t\geq1$ when parameterised by the target width $\tim(\gcal)$.

    Then we move to the complexity of approximating TIM width and provide two approximation lower bounds which hold even for temporal graphs with two snapshots. First, the reduction from domino treewidth rules out an \FPT approximation scheme unless $\FPT=\Wone$. Running such a scheme with $\varepsilon=1/(2k)$ would decide whether the TIM width is at most $k$, since a returned decomposition of width at most $k+\tfrac12$ has integral width at most $k$.
    Second, we use the constant-factor inapproximability of treewidth on cubic bipartite graphs~\cite{bonnet2026constant} in combination with the domino treewidth construction to rule out a polynomial-time constant-factor approximation unless $\mathsf{P}=\mathsf{NP}$.

    These bounds leave room for an \FPT-time constant-factor approximation and for polynomial- or \FPT-time approximations with a factor that grows with $k$. 
    Towards the latter, we give a preliminary positive result on temporal graphs with two snapshots. Using the relation to domino treewidth, we obtain an \FPT time $\mathcal O(k^5)$-factor approximation for TIM width. For that we complete each snapshot component to a clique in the footprint. If the TIM width is at most $k$, the resulting graph has both treewidth and maximum degree bounded in terms of $k$, allowing us to compute a domino decomposition with bag size $\mathcal O(k^3)$. We assign each snapshot component to a domino bag containing it, and use a two-colouring of the decomposition tree to move components into bags of the appropriate time layer.

\section{TIM decompositions and component overlap}
    A \textit{temporal graph} $\gcal=(V,E,\lambda)$ consists of a static graph $G=(V,E)$, known as the \textit{footprint}, and a \textit{labelling} function $\lambda$ assigning to every static edge $e$ a finite, nonempty set of positive time labels $\lambda(e)$. We assume $V\neq\emptyset$; for $V=\emptyset$, we set $\tim(\gcal)=0$ and handle this trivial case separately.
    If $E\neq\emptyset$, the largest value assigned by $\lambda$ is referred to as the \textit{lifetime} \lifetime; if $E=\emptyset$, we set $\lifetime:=1$, giving the edgeless graph one empty snapshot. Alternatively, a temporal graph can be defined as a sequence $\mathcal{G} = \big( G_t = (V, E_t) \big)_{t \in [\Lambda]}$ of static \textit{snapshots}~$G_t$.
    The~two representations are equivalent via $E_t := \{ e \in E : t \in \lambda(e) \}$ and $\lambda(e) := \{ t \in [\Lambda] : e \in E_t \}$.  

    A temporal graph contains $n:=\lvert V\rvert$ static vertices, $m:=\lvert E\rvert$ static edges, $n\Lambda=|V\times[\Lambda]|$ temporal vertices, and $M:=\sum_{t\in[\Lambda]}|E_t|$ temporal edges. In this paper we consider the temporal graph to be given in the \textit{time-labelled representation} with input size $n+M$, by storing the vertex set once and listing all temporal edges explicitly.
    To differentiate between contrasting notions of connected components, we call a connected component of the footprint graph a \emph{footprint component}, and a connected component of a snapshot a \emph{snapshot component}.

    \begin{definition}[TIM decomposition, Enright et al.~\cite{enright2026tim}]
        A \emph{TIM decomposition} of a temporal graph with connected footprint is a triple $(T,(B_i)_{i\in V(T)},\tau)$, where $T$ is a tree, the bags $B_i\subseteq V$ are nonempty, and $\tau:V(T)\to[\Lambda]$, satisfying:
        \begin{enumerate}
        \item For each $(v,t)\in V\times[\Lambda]$, exactly one node $i$ has $v\in B_i$ and $\tau(i)=t$.
        \item For each $uv\in E_t$, some node $i$ has $\tau(i)=t$ and $\{u,v\}\subseteq B_i$.
        \item Nodes $i,j$ are adjacent exactly when $B_i\cap B_j\neq\emptyset$ and $|\tau(i)-\tau(j)|=1$.
        \end{enumerate}
        The width is $\max_i|B_i|$, and $\tim(\gcal)$ is the minimum width over all TIM decompositions.
        If the footprint is disconnected, restrict every snapshot $G_t$ to each footprint component, keeping the time set $[\Lambda]$. A TIM decomposition of $\gcal$ is the disjoint union of decompositions of these restricted sequences. Its width is the maximum of the component widths, and $\tim(\gcal)$ is defined accordingly.
    \end{definition}
    We may refer to the bags of a TIM decomposition as \textit{TIM bags}.

    The decision problem we study asks whether $\tim(\gcal)\leq k$, when given $\gcal$ and $k$; the constructive version must return a witnessing decomposition. Note that, in contrast to ordinary treewidth, TIM width does not subtract one from the largest bag size.

    \subsection{Characterisation of TIM decomposition using the overlap graph}
\begin{figure}[tb]
        \centering
        \includegraphics[width=0.7\textwidth]{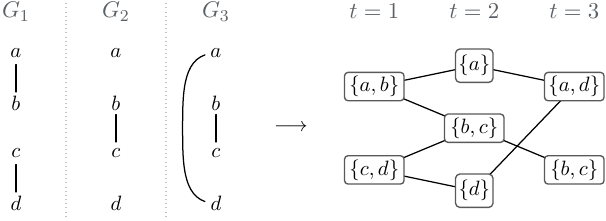}
        \caption{Temporal graph $\mathcal G=(G_1,G_2,G_3)$ (left) and its component overlap graph $\ov(\mathcal G)$ (right). Two nodes in consecutive layers are adjacent when their components intersect.}
        \label{fig:component-overlap}
    \end{figure}

    To compute TIM decompositions, we reformulate the problem as a \textit{weighted graph partitioning problem}. Since each snapshot component must be fully contained in one single TIM bag, we represent it by one weighted node\footnote{We use node here to differentiate them from the vertices of the temporal graph.}.
    \begin{definition}[overlap graph]
        The \emph{component overlap graph} $\ov(\gcal)$ of a temporal graph $\gcal$ is the graph with a node $(C,t)$ for every component $C$ of snapshot $(V,E_t)$, including singletons, and an edge between each pair of components $(C,t)$ and $(C',t+1)$ with $C\cap C'\neq\emptyset$. Write $K:=\ov(\gcal)$ and $N:=|V(K)|\leq |V|\Lambda$.
    \end{definition}
    For $t\in[\Lambda]$, let $V_t(K):=\{(C,t)\in V(K)\}$ denote the \emph{time layer} at $t$. A nonempty set $B\subseteq V(K)$ is \emph{single-time} if $B\subseteq V_t(K)$ for some $t\in[\Lambda]$; we denote this unique time by $\tau(B)$.
    When the footprint $G$ is connected, the graph $K$ is connected: the nodes containing each static vertex trace a path through all times, and footprint edges connect these paths.
    See Figure~\ref{fig:component-overlap} for an illustration.
    \begin{definition}[Quotient graph]
        For a graph $J$ and a partition $\mathcal P$ of $V(J)$, the \emph{quotient graph} $J/\mathcal P$ is the simple graph with node set $\mathcal P$ in which two distinct parts are adjacent if and only if an edge of $J$ has one endpoint in each part. Thus loops are discarded and multiple edges are replaced by a single edge.
        The \emph{weight} of a part $P_i\in \mathcal P$ is the sum of the weights of its nodes, so $w(P_i):=\sum_{(C,t)\in P_i} \lvert C\rvert$.
    \end{definition}
    For a connected footprint, finding a TIM decomposition is equivalent to partitioning each layer $V_t(K)$ into parts so that the quotient of $K$ by the resulting partition is a tree.
    \begin{lemma}[Equivalence]\label{lem:overlap}
        Let $\gcal$ have a connected footprint and $K=\ov(\gcal)$. TIM decompositions correspond to partitions $\mathcal P$ of $V(K)$ into single-time parts such that the quotient graph $K/\mathcal P$ is a tree. The size of a TIM bag is equal to the weight of the corresponding part.
    \end{lemma}
    \begin{proof}
        At each time $t$, the bags partition $V$, and edge coverage forces every snapshot component into one bag. Hence these bags correspond to a partition of $V_t(K)$. Conversely, a part $B\subseteq V_t(K)$ defines the TIM bag $\bigcup_{(C,t)\in B}C$ with time label $\tau(B)=t$ and size equal to the weight of $B$. Two such bags intersect at consecutive times if and only if their corresponding parts are adjacent in $K/\mathcal P$. Thus the quotient is precisely the decomposition graph, proving both directions.
    \end{proof}

    \begin{lemma}[Constructing the overlap graph]\label{lem:finding-overlap-quotient}
        Given a temporal graph $\mathcal{G}$ with $n$ vertices and lifetime $\Lambda$, constructing the overlap graph $K=\ov(\mathcal{G})$ and, for a given partition $\mathcal{P}$, its quotient $K/\mathcal{P}$ requires $O(\Lambda n^2)$ time.
    \end{lemma}
    \begin{proof}
        To construct $K$, we must determine the connected components of each snapshot. This can be done using a BFS, and requires $O(n+|E_t|)$ for the snapshot at time $t$. Doing this for every snapshot requires $O(\Lambda n + M)$ time. This gives us a vertex set of size at most $n\Lambda$, since there are at most $n$ connected components of a snapshot. To find the set of edges in $K$, we compare the connected components of consecutive snapshots. This requires $O(\Lambda n^2)$ time. This dominates the runtime of finding the nodes of $K$, since $n^2\Lambda \geq M$.
        From $K$, we can find $K/\mathcal{P}$ in a linear pass of the nodes and edges of $K$. This then requires $O(\Lambda n^2)$ time.
    \end{proof}

    \subsection{Instance compression}
    In this paper, we are looking for algorithms which return a TIM decomposition.
    Since a TIM decomposition must have at least one bag for every snapshot in the temporal graph, its size has a linear dependence on the lifetime of the temporal graph. If the temporal graph contains many empty snapshots (i.e.~its lifetime is not a polynomial of the instance size $n+M$) this is unnecessary.

    Therefore, we will instead compute the TIM decomposition of a \textit{compression} of the given temporal graph, where sufficiently long contiguous intervals of empty snapshots are removed. We will call such contiguous intervals \textit{empty runs}. 
    \begin{definition}[Compressed graph]
        Let \gcal be a temporal graph with $n\geq1$ vertices. The \textit{compression} $\gcal'$ of \gcal is a temporal graph obtained from \gcal by replacing each maximal empty run of length $r$ with an empty run of length $\min\{r,2n\}$.
    \end{definition}
    \begin{lemma}[Compressing a temporal graph]\label{lem:compression-time-lifetime}
        Let \gcal be a temporal graph and $\gcal'$ its compression. Then $\gcal'$ has lifetime at most $(2n+1)M$, and can be computed in $O(M)$ time, if the temporal edges are sorted in the input, and $O(M\log M)$ time otherwise. 
    \end{lemma}
    \begin{proof}
        In any temporal graph, there are $q\leq M$ distinct nonempty snapshots, up to $q-1$ empty runs between them, and possibly an empty run before the first nonempty snapshot. Following compression, empty runs have length at most $2n$. 
        Thus, the lifetime $\Lambda'$ of the compressed graph $\gcal'$ is $\lifetime'\leq q + 2nq\leq (2n+1)M$.

        The input graph \gcal is given to us as a set of vertices and a set of temporal edges. We begin by ordering the temporal edges chronologically, which takes $O(M\log M)$ time. We now describe a simple algorithm for compressing the temporal graph.
        If $M=0$, no compression is needed. 
        Otherwise, we process the nonempty snapshots in chronological order. Let $t_1<\cdots<t_q$ denote their original time labels of the temporal edges. Set $t'_0:=0=:t_0$, and, for each $i\in[q]$, assign every temporal edge at time $t_i$ the new label $t'_i:=t'_{i-1}+\min\{t_i-t_{i-1},2n+1\}$. Then every empty run in the output has length at most~$2n$. This scan takes $O(M)$ time after sorting.
    \end{proof}
    Next, we show that shortening empty runs preserves TIM width.
    \begin{lemma}\label{lem:empty-compression}
        Let $\gcal$ be a temporal graph and $\gcal'$ its compression. Then $\tim(\gcal)=\tim(\gcal')$.
    \end{lemma}
    \begin{proof}        
        It suffices to consider a connected footprint, since the compression is performed in every component and TIM width is defined as their maximum width. Let $(T,(B_i),\tau)$ be a TIM decomposition of $\mathcal{G}$. Every bag at a time $1<t<\Lambda$ has a neighbour in each adjacent layer. Thus all leaves of $T$ lie at times $1$ or $\Lambda$. Since each layer can have at most $n$ bags, $T$ has at most $2n$ leaves and at most $2n-2$ nodes of degree at least three.

        If an empty run has more than $2n$ layers, some layer strictly between the first and last contains no node of degree at least three. Every node in that layer has exactly one predecessor and one successor. Suppress these nodes and remove the corresponding snapshot, shifting subsequent time labels down by one. This suppression gives exactly the required overlap edges: a suppressed bag is contained in both its neighbouring bags, and any vertex shared by bags on the two neighbouring layers belongs to a bag in the removed layer. All other adjacencies and all remaining bag sizes are unchanged. Repeating this operation shortens every empty run to at most $2n$ without increasing the width.

        So far, we have shown that the compressed graph $\gcal'$ has TIM width at most that of the original instance. To prove equality, we must also show that compression cannot decrease the optimum: every decomposition of $\gcal'$  must extend a decomposition of $\gcal$ without increasing its width. 
        We do this by restoring a deleted empty layer by subdividing each tree edge between its neighbouring layers with a bag equal to the intersection of its endpoint bags. 
        These nonempty intersections partition $V$, and no new bag is larger than its endpoints, so this gives a TIM decomposition of the same width. A shortened run keeps at least $2n\geq2$ empty layers, allowing all deleted layers, including those in an initial run, to be restored in this way. Thus shortening preserves TIM width.
    \end{proof}
    If the information of the existence and length of empty runs is given, we can undo the process:
    \begin{lemma}[Recovering the uncompressed temporal graph]\label{lem:decompressing-time}
        When given the length and location of removed runs in a compressed temporal graph, we can readd empty runs to recover the original temporal graph in time $O(M)$. Similarly, with this information and a TIM decomposition of the compressed graph, we can find and return a TIM decomposition of the original graph in time $O(n\Lambda)$.
    \end{lemma}

    \begin{proof}
        We can recover the original temporal graph by simply changing the times of the time-edges to accommodate the empty runs. This takes at most $O(M)$ time.
        To return a TIM decomposition of the original graph, we use the subdivision operation in \autoref{lem:empty-compression}. This takes $O(nc)$ time for each removed run of length $c$. Performing this for each such run gives us the required runtime bound.
    \end{proof}
    \iflong
    In the remainder of the paper, we will always work with the compressed graph and execute this compression before any algorithm. By Lemmas~\ref{lem:empty-compression} and~\ref{lem:compression-time-lifetime}, this preserves TIM width and bounds the lifetime of the processed instance by $O(n(M+1))$.
    \fi
    
\section{Exact computation}
This section focusses on the computational complexity of finding the \emph{exact} value of the TIM width of a temporal graph. In \autoref{sec:approx} we will consider approximating this value. We begin with an \XP algorithm for TIM width, and complement it with an intractability result.

\subsection{\XP algorithm for TIM width}\label{sec:xp-draft}

We present an \XP algorithm that decides whether $\gcal$ has a TIM decomposition of width at most $k$ and computes one if it exists. We use the component overlap graph to run a dynamic program. We can think of the algorithm as guessing a bag of the eventual TIM decomposition, and recursing on the connected components of the decomposition found by removing this bag. That is, for each guess of a TIM bag, we check that we can find a decomposition of the rest of the component overlap graph that supports this choice. 

Let $\gcal$ be a temporal graph and let $K$ be its component overlap graph. We process each footprint component separately, so we may assume that $K$ is connected. 
By definition, each bag of any TIM decomposition of \gcal of width at most $k$ is the union of whole snapshot components (each represented by a node in $K$) from one time step. Its size is exactly the sum of their weights.
Therefore, the dynamic program considers the family $\mathcal B_k$ of nonempty subsets of nodes of $K$ for which (1) all nodes are from the same time layer, and (2) the total weight is at most $k$.
We call each $B\in\mathcal B_k$ an \emph{admissible part}. Each bag of a TIM decomposition of width at most~$k$ corresponds to an admissible part.

\begin{figure}[t]
    \centering
    \includegraphics[width=\linewidth]{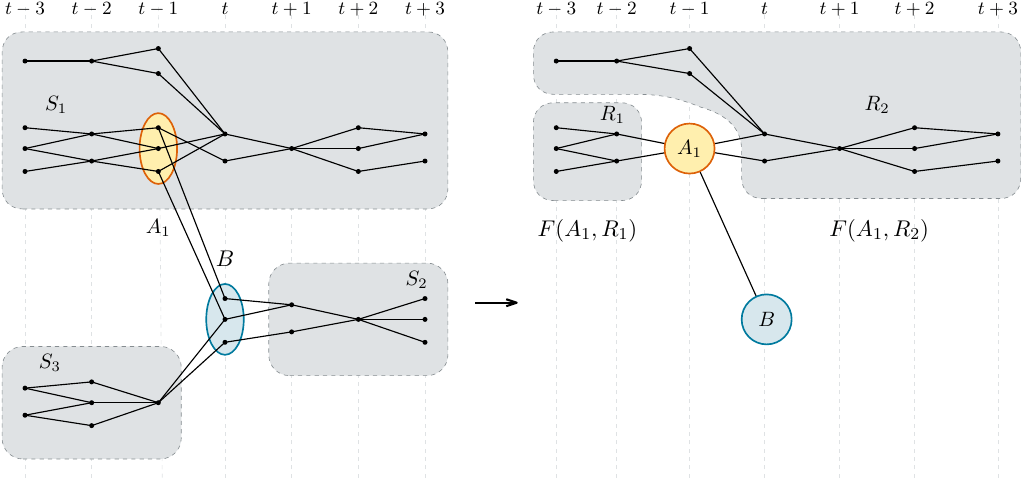}
    \caption{One DP transition for $F(B,S_1)$. The part $A_1$ contains all neighbours of $B$ in $S_1$. Deleting $A_1$ leaves two components, $R_1$ and $R_2$, giving the recursive states $F(A_1,R_1)$ and $F(A_1,R_2)$. The two vertices above $A_1$ at time $t-1$ remain in $R_2$.}
    \label{fig:xp-branches-draft}
\end{figure}

A state $F(B,S)$ of the dynamic program fixes an admissible parent part $B$ and a connected component $S$ of $K-B$. It asks whether we can partition $S$ into admissible parts that form a quotient tree attached to $B$ by exactly one edge.
To evaluate $F(B,S)$, we try every admissible attachment part $A\subseteq S$ that contains all neighbours of $B$ in $S$. A choice of $A$ succeeds if $F(A,R)$ is true for every connected component $R$ of $K[S\setminus A]$, as illustrated in \autoref{fig:xp-branches-draft} for one choice $A_1$ with two connected components $R_1$ and $R_2$ of $K[S_1\setminus A_1]$.

In the end, the procedure will determine whether each admissible part can be the root of a TIM decomposition of width at most $k$:
We fill the table in increasing order of $|S|$, where $S$ is a nonempty connected component of $K-B$. For a singleton $S=\{v\}$, the state $F(B,S)$ is true exactly when $w(v)\leq k$. For larger components, each recursive state concerns a strictly smaller component. After filling the table, we try every admissible root part $B$ and accept if $F(B,S)$ is true for every component $S$ of $K-B$.

The \XP bound is found by bounding the number of states we must consider.
Storing one successful choice $A$ per true state lets us recover the decomposition.

\begin{theorem}\label{thm:xp-draft}
    Given a temporal graph $\mathcal{G}$ and an integer $k\geq1$, one can decide whether $\mathcal{G}$ has a TIM decomposition of width at most $k$ in $(n+M)^{\mathcal{O}(k)}$ time.
    In the affirmative case, the algorithm returns a decomposition of the compression of \gcal using $\mathcal{O}(n^2(M+1))$ space.
\end{theorem}
\begin{proof}
    Let $\gcal$ be a temporal graph. The case $M=0$ follows directly from the edgeless-graph convention, so assume $M\geq 1$.
    By \autoref{lem:empty-compression} and \autoref{lem:compression-time-lifetime}, we can compress the input in $\mathcal O(M\log M)$ time without changing its TIM width. From this point onwards, we write $\mathcal{G}$ for the compressed temporal graph and $\Lambda$ for its lifetime. In particular, $\Lambda=\mathcal O(nM)$.
    Let $K=\ov(\gcal)$ be the component overlap graph of $\gcal$.    
    We process each footprint component separately, so we may assume that $K$ is connected. 
    
    Recall that each bag of any TIM decomposition of \gcal of width at most $k$ is the union of whole snapshot components (each represented by a node in $K$) from one time step. Its size is exactly the sum of their weights.
    Therefore, we define the family of nonempty subsets of nodes of $K$ for which (1) all nodes are from the same time layer, and (2) the total weight is at most $k$. Formally, let
    \[
        \mathcal B_k := \bigcup_{t\in[\Lambda]}
        \left\{B\subseteq V_t(K) \colon \sum_{(C,t)\in B}|C|\leq k
        \text{ and } B\neq\emptyset\right\}.
    \]
    We call each $B\in\mathcal B_k$ an \emph{admissible part}. Each bag of a TIM decomposition of width at most~$k$ corresponds to an admissible part.

    \smallskip \noindent\textbf{The dynamic program.}\quad
    We compute the TIM decomposition using a dynamic program (DP).    
    A state $F(B,S)$ of the DP fixes an admissible parent part $B\in\mathcal B_k$ and a connected component $S$ of $K-B$ and asks whether we can partition $S$ into admissible parts that form a quotient tree attached to $B$ by exactly one edge.
    Intuitively, we build the TIM decomposition recursively, one branch at a time. The state $F(B,S)$ asks whether we can group the snapshot components in $S$ into bags of size at most $k$ that form a branch, with a single root bag attaching it to the parent bag $B$.
    
    Let $N_K(B)$ be the set of nodes outside $B$ adjacent to a node in $B$, and let $\operatorname{cc}(H)$ denote the family of vertex sets of the connected components of a graph $H$. We evaluate $F(B,S)$ using the recurrence
    \iflong
    \[
        F(B,S) =
        \bigvee_{\substack{A\in\mathcal B_k,\ A\subseteq S \\ N_K(B)\cap S\subseteq A}}
        \ \bigwedge_{R\in\operatorname{cc}(K[S\setminus A])} F(A,R).
    \]
    \else
    $F(B,S) =
        \bigvee_{\substack{A\in\mathcal B_k,\ A\subseteq S \\ N_K(B)\cap S\subseteq A}}
        \ \bigwedge_{R\in\operatorname{cc}(K[S\setminus A])} F(A,R)$.
    \fi
    That is, we try each admissible part $A$ in $S$ that contains all neighbours of $B$ in $S$. 
    The state is true if some such $A$ allows every component left after deleting $A$ to form a branch attached to $A$. An empty disjunction is false, and an empty conjunction is true, so a candidate $A=S$ would succeed immediately. 
    This is because $A\in \mathcal{B}_k$ and contains the entire component $S$, so it contains at most $k$ vertices which are all at the same time.
    In \autoref{fig:xp-branches-draft}, the choice $A_1$ leaves two components, so it succeeds exactly when both $F(A_1,R_1)$ and $F(A_1,R_2)$ are true.
    Each recursive state $F(A,R)$ has the required form. The set $R$ is also a connected component of $K-A$ because $S$ has no neighbours outside $B\cup S$ and all neighbours of $B$ in $S$ lie in $A$.
    
    In the end, the procedure will determine whether each admissible part can be the root of a TIM decomposition of width at most $k$:
    We fill the table in increasing order of $|S|$, where $S$ is a nonempty connected component of $K-B$. For a singleton $S=\{v\}$, the state $F(B,S)$ is true exactly when $w(v)\leq k$. For larger components, each recursive state concerns a strictly smaller component. After filling the table, we try every admissible root part $B$ and accept if $F(B,S)$ is true for every component $S$ of $K-B$.

    We fill the table for all $B\in\mathcal B_k$ and $S\in\operatorname{cc}(K-B)$ in increasing order of $|S|$. Each recursive entry is then already available because $R\subseteq S\setminus A$ and $A$ is nonempty. For example, for a singleton $S=\{v\}$, the only possible attachment is $A=S$, which succeeds exactly when $w(\{v\})\leq k$. After filling the table, accept the footprint component if
    \iflong
    \[
        \exists B\in\mathcal B_k\colon\ \forall S\in\operatorname{cc}(K-B)\colon\ F(B,S).
    \]
    \else
    $\exists B\in\mathcal B_k\colon\ \forall S\in\operatorname{cc}(K-B)\colon\ F(B,S)$.
    \fi
    We call such an admissible part $B$ a successful root part.

    \smallskip \noindent\textbf{Correctness.} \quad
    By \autoref{lem:overlap}, we need to show that the algorithms accepts a footprint component exactly when its overlap graph $K$ can be partitioned into admissible parts whose quotient is a tree.
    To test for such a partition, the algorithm fixes a part $B$ and checks whether each component left after deleting $B$ can attach to $B$.
    The following claim justifies that one can check these components independently, both for a candidate root part $B$ in the graph $K$ and for an attachment part $A$ in $K[S]$.
    \begin{claim}\label{clm:xp-attachment}
        Let $J$ be a connected induced subgraph of $K$ and let $X\subseteq V(J)$ be an admissible part. Then $J$ has a partition into admissible parts with tree quotient and with $X$ as a part if and only if every $U\in\operatorname{cc}(J-X)$ can be partitioned into admissible parts that, together with $X$, give a tree quotient of $J[X\cup U]$ in which $X$ has degree one.
    \end{claim}

    \begin{claimproof}
        $(\Rightarrow)$\quad Assume there is such a tree quotient of $J$ with $X$ as a part, and fix a component $U$ of $J-X$. We show that $U$ can be partitioned into admissible parts that, together with $X$, give a tree quotient of $J[X\cup U]$ in which $X$ has degree one.
        Keep $X$ as is and replace each other part $P$ by $P\cap U$, discarding empty intersections. Each remaining part is still admissible, since it stays in the same time layer and its weight can only decrease.
        For this fixed $U$, each original part contributes at most one part, so we can label the remaining parts by their original names. Every edge of the new quotient joins nodes that were already adjacent in the original tree, since each edge of $J[X\cup U]$ is also an edge of $J$. The new quotient is therefore acyclic.
        The parts inside $U$ are connected in the new quotient because $J[U]$ is connected. Since $J$ is connected, at least one edge joins $U$ to $X$. If $X$ had two neighbours in the new quotient, a path between them through the parts inside $U$ would give a cycle with $X$. Thus the new quotient is a tree in which $X$ has degree one.

        $(\Leftarrow)$\quad Assume every $U\in\operatorname{cc}(J-X)$ can be partitioned into admissible parts that, together with $X$, give a tree quotient of $J[X\cup U]$ in which $X$ has degree one. Combine the partitions for all components of $J-X$ and add $X$ as one part. No edge joins distinct components of $J-X$, so the individual quotient trees meet only at $X$ and their union is a tree. If $J-X$ is empty, the quotient is the single part $X$.
    \end{claimproof}
    Now, we prove via induction on $|S|$ that the recurrence returns true exactly when $S$ has a partition witnessing the condition of $F(B,S)$. 
    For the induction base, observe that if $S=\{v\}$, its only partition uses $\{v\}$ as a part. Since $K$ is connected, $v$ has a neighbour in $B$, so this partition is a witness exactly when $\{v\}$ is admissible (has weight at most $k$).
    
    For larger $S$, suppose a witnessing partition exists. In its quotient tree on $K[B\cup S]$, let $A$ be the unique neighbour of $B$. Then $A$ contains $N_K(B)\cap S$, and deleting $B$ leaves a tree quotient of $K[S]$ with $A$ as a part. Applying \autoref{clm:xp-attachment} with $J=K[S]$ and $X=A$ gives a witness for each $F(A,R)$. These entries are true by induction, so the recurrence returns true.
    Conversely, if the recurrence returns true, let $A$ be a successful attachment part. By induction, each required state $F(A,R)$ has a witnessing partition. By \autoref{clm:xp-attachment}, these partitions combine into a partition of $S$ with tree quotient and with $A$ as a part. All neighbours of $B$ in $S$ lie in $A$, and there is at least one neighbour since $K$ is connected. Adding $B$ thus attaches it to the quotient tree by exactly one edge, giving a witness for $F(B,S)$.

    Applying \autoref{clm:xp-attachment} with $J=K$ and $X=B$ shows that the root test succeeds exactly when $K$ has a partition into admissible parts with tree quotient. By \autoref{lem:overlap}, this is equivalent to a TIM decomposition of width at most $k$ for the footprint component. The algorithm accepts $\mathcal G$ if every footprint component passes its root test.
        
    \smallskip \noindent\textbf{Running time.}\quad
    There is a bounded number of states:
    With $N=\lvert V(K)\rvert$, there are at most $N^{\mathcal O(k)}$ admissible parts, at most $N$ states per parent part, and at most $N^{\mathcal O(k)}$ choices per state. Each choice performs polynomial work in $N$.
    Each recursive entry $F(A,R)$ concerns the node set $R$ of a connected component of $K[S- A]$. Since $A\neq\emptyset$, every such $R$ has $|R|<|S|$. We can therefore evaluate the states in increasing order of the size of their remaining component, ensuring that every recursive entry is already computed when it is needed. The total running time is $N^{\mathcal{O}(k)}=(n+M)^{\mathcal{O}(k)}$.
        
    Storing a successful choice of $A$ for each true state allows us to reconstruct the partition and hence a TIM decomposition of the compressed instance. 
    When we compress the graph, we can store the size and time of removed intervals.
    With this information, one could restore an uncompressed TIM decomposition of the same width using \autoref{lem:empty-compression} and \autoref{lem:decompressing-time}.    
\end{proof}

\subsection{\Wtee-hardness for TIM width with $\lifetime=2$}\label{sec:w-hard}
    In this section we show that computing TIM width is \Wtee-hard, even for temporal graphs with lifetime $\Lambda=2$. We do this by relating the TIM width of a temporal graph with two snapshots to the domino treewidth of a static graph.
    A \emph{domino tree decomposition} is a tree decomposition in which each vertex of a static graph $H$ occurs in at most two bags. Its optimum width, with the usual bag size minus-one convention, is denoted by $\dtw(H)$.

\begin{figure}[tbp]
        \centering
        \includegraphics[width=\linewidth]{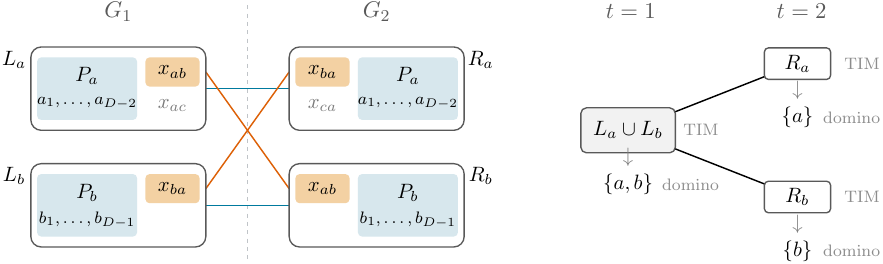}
        \caption{Illustration of the construction of \autoref{lem:domino}. Left: The snapshot components $L_a,L_b$ in $G_1$ and $R_a,R_b$ in $G_2$. The blue regions indicate the shared padding vertices, and the orange regions indicate the shared vertices corresponding to the edge $ab$. Right: Merging $L_a$ and $L_b$ at time~1 resolves the cycle, giving a TIM bag containing $L_a\cup L_b$ and a domino bag containing both $a$ and $b$.}
        \label{fig:domino-tim}
    \end{figure}

    \subparagraph*{Intuition (see \autoref{fig:domino-tim}).} Let $H=(V_H,E_H)$ be a static graph. We will construct a temporal graph $\mathcal G$ with two snapshots $G_1$ and $G_2$ such that $\dtw(H)$ corresponds to $\tim(\mathcal G)$. For each vertex $v\in V_H$, we create one connected component $L_v$ in $G_1$ and a second component $R_v$ in $G_2$. The vertices within each such component depend on the neighbourhood of $v$ in $H$. 
    
    Since $L_v$ and $R_v$ will form static components within a snapshot, we know that in any valid TIM decomposition there must be a bag at time 1, respectively 2, containing all vertices of $L_v$, respectively~$R_v$. These two TIM bags will represent the two domino bags in which $v$ appears in the domino decomposition. 

    Additionally, we will construct $L_v$ and $R_v$ to share at least one vertex, which enforces that the two TIM bags containing $L_v$ and $R_v$ must be adjacent in the overlap graph. Refer to the blue regions within each bag in \autoref{fig:domino-tim} and the parallel blue edges connecting two bags for an illustration of this overlap.
    
    Next, we must ensure that every static edge $uv\in E_H$ is covered by a bag in the TIM decomposition.
    For that, we add two fresh vertices: one to $L_v\cap R_u$ and another to~$L_u\cap R_v$ (refer to the yellow regions within each bag in \autoref{fig:domino-tim}).
    If all four components~$L_u,L_v,R_u,R_v$ were contained in four separate TIM bags in the decomposition, then the overlaps would form a cycle through these bags. However, cycles are not allowed in a TIM decomposition as it must form a tree. As a result, ($L_u$ and $L_v$) or ($R_u$ and $R_v$) must be contained in the same bag. This gives a domino bag containing both $u$ and $v$. Refer to the right side of \autoref{fig:domino-tim} for an illustration of how this cycle is resolved by merging $L_u$ and $L_v$ into a single bag.

    Finally, we pad every snapshot component until they all have the same size $D>\Delta(H)$. Otherwise, a component of a vertex with a large degree in $H$ would dominate the width. By making every component the same size, a TIM bag containing the components for $r$ static vertices always has size $Dr$. As a result, the TIM and domino width differ only by this scaling and the minus-one convention for domino treewidth.
    
    \medskip
    The following lemma formalizes this correspondence, allowing us to translate a target domino width into a target TIM width.
    \begin{lemma}\label{lem:domino}
        Let $H=(V_H,E_H)$ be a connected static graph with at least two vertices and let $D\geq\Delta(H)+1$ be an integer. There exists a temporal graph $\gcal_H$ on $D|V_H|$ vertices with two snapshots, whose connected snapshot components all have size $D$, such that
        $\tim(\gcal_H)=D\bigl(\dtw(H)+1\bigr)$.
    \end{lemma}
    \begin{proof}
        We build $\gcal_H$ from two snapshots with one component of size $D$ per vertex of $H$ in each snapshot. In the forward direction, the overlaps force edge coverage in the domino bags. In the reverse direction, the domino tree controls the overlaps between the TIM bags.

        For every ordered pair $(u,v)$ with $\{u,v\}\in E_H$, introduce a vertex $x_{uv}$. Thus each edge $\{u,v\}$ gives two vertices, $x_{uv}$ and $x_{vu}$. For each $v\in V_H$, introduce a padding set $P_v:=\{v_i\colon 1\leq i\leq D-\deg_H(v)\}$. Let $U$ be the union of all these vertex sets. For every $v\in V_H$, with neighbourhood $N_H(v)$, define
        \iflong\[
            L_v:=P_v\cup\{x_{vu}\colon u\in N_H(v)\},
            \qquad
            R_v:=P_v\cup\{x_{uv}\colon u\in N_H(v)\}.
        \]
        \else
            $L_v:=P_v\cup\{x_{vu}\colon u\in N_H(v)\}$ and $R_v:=P_v\cup\{x_{uv}\colon u\in N_H(v)\}$.
        \fi
        Each $x_{uv}$ belongs to exactly one set $L_u$ and one set $R_v$, and each padding vertex belongs to the two sets indexed by its own vertex of $H$. Thus $(L_v)_{v\in V_H}$ and $(R_v)_{v\in V_H}$ are both partitions of $U$ into sets of size $D$, and $|U|=D|V_H|$.

        Define $\gcal_H$ by its snapshots $G_1=(U,E_1)$ and $G_2=(U,E_2)$, where
        \begin{align*}
            E_1:=\bigl\{\{v_1,z\}:v\in V_H,\ z\in L_v\setminus\{v_1\}\bigr\},\qquad E_2:=\bigl\{\{v_1,z\}:v\in V_H,\ z\in R_v\setminus\{v_1\}\bigr\}.
        \end{align*}
        The centre $v_1$ of each component $L_v$ and $R_v$ exists since $D>\deg_H(v)$ and thus $P_v\neq\emptyset$.
        The components of each snapshot are therefore stars on the sets $L_v$ and $R_v$. Since $D\geq2$, we have $E_2\neq\emptyset$, so $\gcal_H$ has lifetime $2$. The intersections of the component vertex sets are exactly
        \[
            L_u\cap R_v=
            \begin{cases}
                P_u, & u=v,\\
                \{x_{uv}\}, & \{u,v\}\in E_H,\\
                \emptyset, & \text{otherwise}.
            \end{cases}
        \]
        In the footprint, the sets $P_v$ link the two stars indexed by each $v$, and the vertices $x_{uv}$ link stars indexed by adjacent vertices of $H$. Since $H$ is connected, the footprint is connected. Refer to \autoref{fig:domino-tim} for an illustration for one single edge $ab$, and to \autoref{fig:domino-construction} for an illustration of the whole construction for $E_H=\{ab,ac\}$.

        $(\Rightarrow):$\quad Let $(T,(B_i)_{i\in V(T)},\tau)$ be a TIM decomposition of $\gcal_H$ of width $w$. For each $v\in V_H$, let $\ell(v)$ and $r(v)$ be the nodes of the unique bags containing $L_v$ at time $1$ and $R_v$ at time $2$, respectively.
        We obtain the domino bag $X_i$ by replacing each snapshot component in $B_i$ with its index $v$. Formally, we define
        \iflong
        \[
        X_i:=\{v\in V_H\colon i=\ell(v)\text{ or }i=r(v)\}.
        \]
        \else
        $X_i:=\{v\in V_H\colon i=\ell(v)\text{ or }i=r(v)\}$.
        \fi
        We show that $(T,(X_i)_{i\in V(T)})$ is a domino tree decomposition of $H$.

        Since $L_v\cap R_v\neq\emptyset$, the nodes $\ell(v)$ and $r(v)$ must be adjacent in the TIM decomposition. Hence each vertex of $H$ occurs in exactly two adjacent bags $X_i$, giving vertex coverage and the subtree-intersection property for the domino decomposition. Now for every edge $uv\in E(H)$, the intersections in our construction force the four edges
        $\ell(u)r(u)$, $\ell(u)r(v)$, $\ell(v)r(u)$, and $\ell(v)r(v)$
        in $T$. Since $T$ is a tree, $\ell(u)=\ell(v)$ or $r(u)=r(v)$, otherwise these edges form a cycle of length four. Thus some bag $X_i$ contains both $u$ and $v$. Consequently, $(T,(X_i)_{i\in V(T)})$ is a domino tree decomposition of $H$. Each $B_i$ is the disjoint union of $|X_i|$ components of size $D$, so $D|X_i|=|B_i|\leq w$ which proves $D(\dtw(H)+1)\leq\tim(\gcal_H)$. \autoref{fig:domino-tim} illustrates this argument for a single edge.
        \begin{figure}[tbp]
            \centering
            \includegraphics[width=0.75\linewidth]{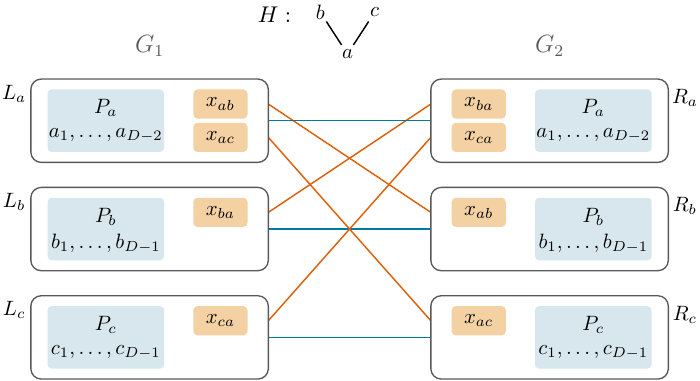}
            \caption{The construction in Lemma~\ref{lem:domino} for $E(H)=\{ab,ac\}$ and $D\geq3$. Each rounded box represent a snapshot component containing $D$ vertices with the internal edges omitted.
            The padding set $P_v=\{v_1,\ldots,v_{D-\deg_H(v)}\}$ lies in both $L_v$ and $R_v$, witnessing $L_v\cap R_v\neq\emptyset$. This enforces the parallel connections in the overlap graph (blue edges).
            For each edge $uv\in E_H$, the distinct vertices $x_{uv}\in L_u\cap R_v$ and $x_{vu}\in L_v\cap R_u$ give the crossed connections in the overlap graph (orange edges).}
            \label{fig:domino-construction}
        \end{figure}

        $(\Leftarrow):$\quad Let $(T,(X_x)_{x\in V(T)})$ be a domino tree decomposition of $H$ of width $q$. Whenever $v$ occurs in only one domino bag $X_x$, attach a new leaf to $x$ with bag $\{v\}$. This does not increase the width, and every vertex now occurs in exactly two adjacent bags. Choose a proper two-colouring $\tau:V(T)\to\{1,2\}$ and set
        \iflong\[
        B_x:=\begin{cases}
        \displaystyle\bigcup_{v\in X_x}L_v,&\tau(x)=1,\\[3pt]
        \displaystyle\bigcup_{v\in X_x}R_v,&\tau(x)=2.
        \end{cases}
        \]
        \else
        $B_x:=\begin{cases} \bigcup_{v\in X_x}L_v,&\tau(x)=1,\\[3pt] \bigcup_{v\in X_x}R_v,&\tau(x)=2.
        \end{cases}$
        \fi
        Let~$T'$~be~the~graph on the nodes $x$ with $B_x\neq\emptyset$ in which $x$ and $x'$ are adjacent exactly when $\tau(x)\neq\tau(x')$ and $B_x\cap B_{x'}\neq\emptyset$. Call $T'$ the \textit{bag overlap graph} of $(B_x)_{x\in V(T')}$.
        We show that $(T',(B_x)_{x\in V(T')},\tau|_{V(T')})$ is a TIM decomposition of $\gcal_H$ of width at most $D(q+1)$.
        By definition of a proper colouring, the two occurrences of each $v\in V_H$ lie at different times under $\tau$. So the bags at each time partition $U$ and contain every component of that snapshot.
        
        It remains to show that $T'$ is a tree. For each $v\in V_H$, let $e_v$ be the edge of $T$ joining the two domino bags containing $v$. We show that the edge set of the bag overlap graph $T'$ is exactly $\{e_v:v\in V_H\}$ and that these edges form a connected subgraph of $T$.
        First note that the temporal bags at the endpoints of $e_v$ both contain the nonempty set $P_v$, so every $e_v$ is an edge of the bag overlap graph.
        Conversely, any overlap between bags at consecutive times comes either from a padding vertex or from a vertex $x_{uv}$ representing an edge of $H$. A padding vertex in $P_v$ gives the edge $e_v$. An edge vertex $x_{uv}$ belongs to the time-$1$ bag containing $L_u$ and the time-$2$ bag containing $R_v$. Since $\{u,v\}\in E_H$, the edge coverage property in the domino decomposition implies that $e_u$ and $e_v$ share an endpoint. If they share their time-$1$ endpoint, the overlap from $x_{uv}$ gives $e_v$. If they share their time-$2$ endpoint, it gives $e_u$.

        This proves that the edges of the bag overlap graph are exactly $\{e_v:v\in V_H\}$. 
        Every nonempty bag is incident with one of these edges. Since $H$ is connected and $e_u$ and $e_v$ meet whenever $\{u,v\}\in E_H$, these edges form a connected subgraph of $T$. Thus $T'$ is a tree.
        
        Each bag of the resulting TIM decomposition has size $|B_x|=D|X_x|\leq D(q+1)$. Taking $q=\dtw(H)$ proves the reverse inequality.
    \end{proof}
    We now use this construction to prove the hardness of computing TIM width.
    \begin{theorem}\label{thm:hard}
        Computing TIM width is W[$t$]-hard for every fixed $t\geq1$ parameterised by the target width, even for temporal graphs with two snapshots.
    \end{theorem}
    \begin{proof}
        \textsc{Domino Treewidth} is XALP-complete and W[$t$]-hard for every fixed $t$~\cite{bodlaender2025partitions}. 
        We give a parameterised reduction from its hard instances $(H,q)$ with $H$ connected and $|V(H)|\geq2$.
        In a domino tree decomposition of width at most $q$, each vertex $v$ occurs in at most two bags, each containing at most $q$ other vertices. Every neighbour of $v$ in $H$ must occur with $v$ in one of these bags, so $\deg_H(v)\leq2q$. Therefore, an instance with $\Delta(H)>2q$ is a no-instance and can be mapped to a fixed no-instance of the TIM width problem.

        For each remaining instance $(H,q)$, we choose a component size $D=\Delta(H)+1$ and construct the temporal graph $\gcal_H$ as in \autoref{lem:domino}. In each snapshot of $\gcal_H$, the component for $v$ then contains $\deg_H(v)$ edge vertices and $D-\deg_H(v)$ padding vertices. Thus every snapshot component of the output has size $D$. The lemma gives
        \iflong
        \[
            \dtw(H)\leq q\quad\Longleftrightarrow\quad
            \tim(\gcal_H)\leq D(q+1).
        \]
        \else
        $\dtw(H)\leq q\ \Leftrightarrow\ \tim(\gcal_H)\leq D(q+1)$.
        \fi
        The construction has polynomial size, and the target parameter is at most $(2q+1)(q+1)$. 
    \end{proof}

\section{Approximation}\label{sec:approx}
    To approximate the TIM width of a temporal graph $\gcal$, we seek a TIM decomposition whose width is close to the optimum $\tim(\gcal)$. A \textit{factor-$c$ approximation} returns a decomposition of width at most $c\cdot\tim(\gcal)$, where the factor can be a fixed constant or grow with the input size.
    In the parameterised setting, the algorithm is given a target width $k$ and runs in time $f(k)(n+M)^{\mathcal{O}(1)}$. For a factor $c(k)\geq1$, it must either return a decomposition of width at most $c(k)k$ or correctly report that $\tim(\gcal)>k$. When $k<\tim(\gcal)\leq c(k)k$, either outcome is allowed. If $c(k)$ is a constant $c$, we call this a \textit{\FPT time constant-factor approximation}.
    An \textit{FPT approximation scheme} takes any $\varepsilon>0$ as an additional input, uses factor $1+\varepsilon$, and runs in time $f(k,1/\varepsilon)(n+M)^{\mathcal{O}(1)}$. Fixing $\varepsilon=c-1$ gives a constant-factor \FPT approximation for every constant $c>1$.

    For TIM width, we first observe that from the domino treewidth reduction in \autoref{lem:domino} we already get two inapproximability results. Since the hard instances have lifetime~2, both lower bounds apply to TIM width with arbitrary lifetime.
    \begin{enumerate}
        \item[1.] Unless $ \FPT=\Wone$, TIM width admits no \FPT approximation scheme (\autoref{cor:no-fpt-scheme}).
        \item[2.] Unless $\mathsf{P}=\mathsf{NP}$, TIM width admits no polynomial-time constant-factor approximation, even when every snapshot component has size four (\autoref{thm:no-poly-approx}).
    \end{enumerate}
    The lower bounds leave room for an \FPT time constant-factor approximation, a polynomial-time approximation with a factor that grows with the input size, or an \FPT time approximation with a factor depending only on the target width $k$.
    Regarding the latter, we can use the connection to domino treewidth to obtain a preliminary result:    \begin{enumerate}
        \item[3.] For lifetime~2, converting domino tree decompositions gives an \FPT time $\mathcal{O}(k^5)$-factor approximation with output width $\mathcal{O}(k^6)$ (\autoref{lem:domino-to-tim-approx}).
    \end{enumerate}

\begin{figure}[tbp]
        \centering
        \includegraphics[width=\linewidth]{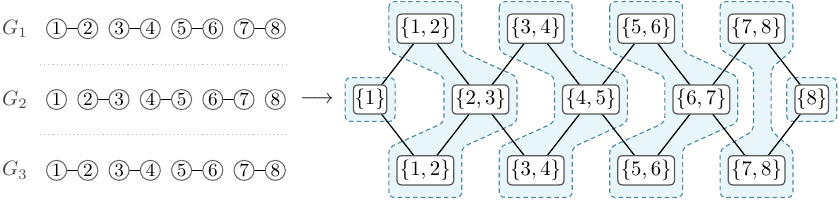}
        \caption{The three snapshots for $m=4$ on the left and their component overlap graph on the right. Dashed regions mark the parts of a static tree-partition of width $6$. Every TIM decomposition must have a bag at time $2$ containing all $8=2m$ vertices.}
        \label{fig:weighted-tree-partition-gap}
    \end{figure}

    Before we present the three results, we briefly discuss the weighted tree-partition relaxation of TIM width.
    For a connected footprint, Lemma~\ref{lem:overlap} identifies TIM width with the minimum width of a tree-partition of the component overlap graph with every part contained in a single time layer. 
    Allowing parts to mix time layers gives the static \textit{weighted tree-partition problem}. This problem admits polynomial-time approximation algorithms with factors depending on the target width $k$~\cite[Corollary~6.2]{bodlaender2025partitions}. However, we show in the example below that the ratio of TIM width to the optimum of this relaxation can grow arbitrarily large and the approximation guarantee therefore does not directly translate.
    \begin{remark*}
        On vertices in $[2m]$, use the odd path matching $\{i, i+1 : i \text{ odd}\}$ at times $1$ and $3$, and the even path matching $\{i, i+1 : i \text{ even}\}$ at time $2$. The vertices of each pair $\{2i-1,2i\}$ share a bag at time $1$ and a bag at time $3$. Each vertex traces a path between these two bags, so the uniqueness of paths in a tree forces both vertices into the same time-$2$ bag. The time-$2$ matching joins consecutive pairs, forcing all $2m$ vertices into one bag. Taking one bag per snapshot attains this bound, so $\tim(\gcal)=2m$.

        In the static tree-partition, put the overlap nodes for $\{2i-1,2i\}$ from times $1$ and $3$ in the same part for each $i$. For $i<m$, add the time-$2$ node for $\{2i,2i+1\}$ to that part. The parts form a path in the quotient, with the time-$2$ singleton nodes $\{1\}$ and $\{2m\}$ attached as leaves. Each part has weight at most $6$, independent of $m$, so the ratio of TIM width to the relaxed width is at least $m/3$. 
        \autoref{fig:weighted-tree-partition-gap} illustrates the case $m=4$.
    \end{remark*}

    \subsection{No \FPT approximation scheme for TIM width}
    Since TIM width is integer-valued, an \FPT approximation scheme with sufficiently small error would also decide whether a temporal graph has TIM width at most a given threshold $k$. Thus we obtain the following directly from the \Wtee-hardness in \autoref{thm:hard} which uses the domino width construction in \autoref{lem:domino} which has lifetime $2$.
    \begin{corollary}\label{cor:no-fpt-scheme}
        Unless $ \FPT=\Wone$, for temporal graphs of lifetime $2$ there is no \FPT approximation scheme that, given a temporal graph $\gcal$, a target width $k\geq1$, and an accuracy parameter $\varepsilon>0$, runs in $f(k,1/\varepsilon)(n+M)^{\mathcal{O}(1)}$ time and either correctly reports that $\tim(\gcal)>k$ or returns a TIM decomposition of $\gcal$ of width at most $(1+\varepsilon)k$.
    \end{corollary}
    \iflong
    \begin{proof}
        Suppose such an \FPT approximation scheme exists. Given an instance $(\gcal,k)$ of lifetime $2$ with $k\geq1$, run it with $\varepsilon=1/(2k)$. Every returned decomposition has integral width at most $k+\tfrac12$, hence at most $k$. Conversely, if $\tim(\gcal)\leq k$, the \FPT approximation scheme cannot correctly report $\tim(\gcal)>k$ and must return a decomposition. Thus accepting exactly when a decomposition is returned decides whether $\tim(\gcal)\leq k$ in $f(k,2k)(n+M)^{\mathcal{O}(1)}$ time. By \autoref{thm:hard}, this implies $ \FPT=\Wone$.
    \end{proof}
    \fi

    \subsection{No polynomial-time constant approximation}
    Bonnet recently showed that treewidth has no polynomial-time constant-factor approximation even on cubic bipartite graphs, unless $\mathsf{P}=\mathsf{NP}$~\cite{bonnet2026constant}. The cubic degree bound lets us transfer this hardness to TIM width using the domino width construction in \autoref{lem:domino}.
    \begin{theorem}\label{thm:no-poly-approx}
        Unless $\mathsf{P}=\mathsf{NP}$, TIM width has no polynomial-time approximation within any fixed constant factor, even for temporal graphs with two snapshots in which every snapshot component has size four.
    \end{theorem}
    \iflong
    \begin{proof}
        By Bonnet~\cite[Theorem~1]{bonnet2026constant}, for every fixed $r>1$ it is NP-hard to distinguish cubic bipartite static graphs $H$ with $\tw(H)\leq k$ from those with $\tw(H)>rk$, given a positive integer $k$.
        For each connected component $C$ of $H$, we have $\tw(C)\leq\dtw(C)$, and Distel et al.~\cite[Equation~(2)]{distel2026} give $\dtw(C)+1\leq84(\tw(C)+1)$ for maximum degree three. 
        Now, we apply the domino width construction from \autoref{lem:domino} to $C$ with $D=4$. This gives a two-snapshot temporal graph $\gcal_C$ in which every snapshot component has size four and $\tim(\gcal_C)=4(\dtw(C)+1)$. Let $\gcal_H$ be the disjoint union of these temporal graphs. Since treewidth and TIM width take the maximum over connected components, we have $4\bigl(\tw(H)+1\bigr) \leq \tim(\gcal_H) \leq 336\bigl(\tw(H)+1\bigr)$.
        The construction takes polynomial time.

        Suppose there is a polynomial-time approximation for TIM width with a fixed factor bounded by an integer $c\geq1$. We use the width returned by this algorithm to distinguish Bonnet's two cases. If $\tw(H)\leq k$, the returned width is at most $336c(k+1)$. If $\tw(H)>rk$, every decomposition of $\gcal_H$, including the one returned by the algorithm, has width greater than $4rk$. Choose $r=168c=2\cdot84c$. Since $k+1\leq2k$ for $k\geq1$, we have $4rk=672ck\geq336c(k+1)$. Thus the returned width is at most $336c(k+1)$ in the first case and strictly greater in the second, even when $k=1$. Comparing it with this threshold distinguishes the two cases in polynomial time, contradicting Bonnet's hardness result unless $\mathsf{P}=\mathsf{NP}$.
    \end{proof}
    \fi

    \subsection{An \FPT approximation for lifetime two}\label{sec:approx-two-snapshots}
    For temporal graphs with lifetime two, we can use the relation to domino treewidth and the existing approximation algorithm for that decomposition. 
    To that end, we turn each snapshot component into a clique, find a domino decomposition, and recover the time layers by moving components between adjacent bags. Since domino treewidth has the property that cliques are in the same bag of the decomposition, this gives us the property that all snapshot components are each contained in a bag of the decomposition. We then massage the domino decomposition to ensure that any bag only contains one time.
    
    \begin{lemma}\label{lem:domino-to-tim-approx}
        Given a temporal graph $\gcal$ of lifetime~2 and a target width $k\geq1$, there is an algorithm running in $f(k)(n+M)^{\mathcal{O}(1)}$ time that either correctly reports $\tim(\gcal)>k$ or returns a TIM decomposition of width $\mathcal{O}(k^6)$. Thus TIM width at lifetime~2 admits an $\mathcal{O}(k^5)$-factor approximation in \FPT time.
    \end{lemma}
    \begin{proof}
        Let $H$ be the static graph obtained from $\mathcal G_\downarrow$ by adding edges such that each snapshot component becomes a clique, as in \autoref{fig:domino-tim-conversion}.
        This preserves the footprint components, which we process individually. Note that a TIM decomposition of a footprint component $U$ is a domino tree decomposition of $H[U]$: The TIM bags cover each snapshot clique and each vertex occurs in exactly two adjacent bags. Thus $\dtw(H)+1\leq\tim(\gcal)$. 

        If $\tim(\gcal)\leq k$, then $\tw(H)\leq\dtw(H)\leq k-1$ and $\Delta(H)\leq 2(k-1)$, since each vertex lies in two snapshot cliques of size at most $k$. We can therefore report $\tim(\gcal)>k$ if the degree bound fails or if the \FPT treewidth algorithm by Bodlaender~\cite{bodlaender1996treewidth} reports $\tw(H)>k-1$.

        Otherwise, we must return a TIM decomposition of width $\mathcal{O}(k^6)$. For each nontrivial connected component of $H$, Bodlaender's domino decomposition algorithm~\cite[Corollary~3.2]{bodlaender1999domino} gives maximum bag size $p=\mathcal{O}(k\Delta(H)^2)=\mathcal{O}(k^3)$ in \FPT time. 
        We show how to convert a domino decomposition with maximum bag size $p$ into a TIM decomposition of width at most $p(p+1)$ in polynomial time.

        Fix a component of $\mathcal G_\downarrow$ with vertex set $U$. Let $T$ be the domino decomposition tree of $H[U]$ with bags $(D_i)_{i\in V(T)}$, and let $K$ be the component overlap graph of $\gcal[U]$.
        In any tree decomposition, every clique of the graph is contained in some bag. Since each snapshot component $C$ is a clique in $H[U]$, we can assign each node $(C,t)$ of $K$ to a node $i$ of $T$ with $C\subseteq D_i$. Overlapping components are then assigned to equal or adjacent nodes, since a shared vertex occurs in at most two adjacent bags. The assigned nodes and the edges witnessed by overlaps form a subtree $S$, since $K$ is connected.

        A node of $S$ could have components from both snapshots (see $A$ and $P$ in \autoref{fig:domino-tim-conversion} middle). To compensate, we adjust this decomposition by moving components up on tree edges. The moves will keep the weight of each part at most $p(p+1)$.

        Root $S$, add a parent above the root, and properly colour the resulting tree with colours $1$ and $2$\iflong (see \autoref{fig:domino-tim-conversion} middle)\fi. Keep each $(C,t)$ at its assigned node if that node has colour $t$, and move it to the parent otherwise. For an edge of $K$ whose endpoints were assigned to the same node, exactly one moves (e.g.~$P$ in \autoref{fig:domino-tim-conversion} moves up). 
        Since both the time labels and the tree colours alternate, two endpoints of any edge which were assigned to adjacent nodes either both stay or both move up.
        Every overlap now maps to a tree edge. The new parts are single-time and their quotient is connected, so \autoref{lem:overlap} gives a TIM decomposition.

        \begin{figure}[tbp]
            \centering
            \includegraphics[width=0.97\linewidth]{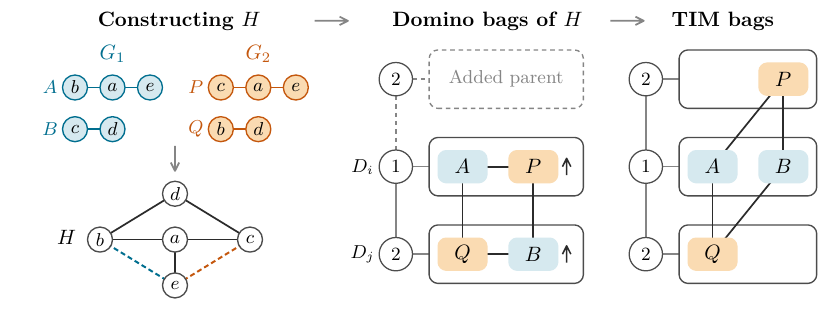}
            \caption{The construction in \autoref{lem:domino-to-tim-approx}. 
            Left: The snapshot components of $G_1$ are $A$ and $B$ (blue), and those of $G_2$ are $P$ and $Q$ (orange). The dashed edges complete the snapshot components to cliques in $H$.
            Middle/Right: The circled numbers give the colour of the domino bag in the middle and time label of the TIM on the right. The boxes contain the content of each bag, lines between boxes show vertex overlaps, and the arrows beside $P$ and $B$ mark that they move to their parent.}
            \label{fig:domino-tim-conversion}
        \end{figure}

        We now show the weight bound. Each node $i$ of $S$ keeps at most $p$ vertices and receives at most $p$ from any child. 
        For each child $j$ of $i$ in $S$, $D_i$ and $D_j$ share a vertex because the edge $ij$ comes from an overlap. Since each vertex of $D_i$ belongs to at most one other domino bag, $i$ has at most $|D_i|\leq p$ children. Also, the added parent receives at most $p$ vertices. Overall, every part has weight at most $p+p^2=\mathcal{O}(k^6)$. Constructing $H$ and converting the domino decomposition both take polynomial time, so the algorithm runs in \FPT time.
    \end{proof}

\section{Outlook}
    
    The main goal for future work is the search for approximation algorithms for TIM width.
    We leave three possibilities: 
    an \FPT time constant-factor approximation, a polynomial time approximation with a factor that grows with the input size, or an FPT time approximation with a factor depending only on the target width.
    Due to the relationship between TIM width of temporal graphs with two snapshots and domino treewidth on static graphs, further results focusing on TIM width in this case may be of independent interest. For example, whether the factor $\mathcal{O}(k^5)$ of the algorithm in \autoref{lem:domino-to-tim-approx} can be improved to a constant.

\clearpage
\paragraph*{Tool and AI assistance disclosure.}
An GPT-6 Astra and GPT-6.1 Sol were used to turn research notes of the authors into preliminary manuscript text, assist with checking arguments and references, and verify LaTeX compilation and layout. The proof idea for \autoref{thm:xp-draft} was generated by ChatGPT-6 Astra, while the full proof was structured by the authors. The authors are fully responsible for the content.

The figures were generated using the Ipe extensible drawing editor~\cite{ipe}. For some of the figures, ChatGPT-6 Astra was used to speed up the creation of the initial Ipe code based on the authors' sketches.

\bibliography{references,TemporalGraphs}

\end{document}